\documentclass[a4paper, amsfonts, amssymb, amsmath, reprint, showkeys, nofootinbib, twocolumn]{revtex4-1}
\usepackage[english]{babel}
\usepackage{graphicx}
\usepackage{dcolumn}
\usepackage{bm}
\usepackage{subcaption}
\usepackage{comment}
\usepackage{xcolor}
\usepackage{float}
\usepackage{titlesec}
\usepackage[pdftex, hidelinks, pdftitle={Article}, pdfauthor={Author}]{hyperref}
\usepackage{scalerel}
\usepackage{tikz}
\usetikzlibrary{svg.path}

\definecolor{orcidlogocol}{HTML}{A6CE39}
\tikzset{
  orcidlogo/.pic={
    \fill[orcidlogocol] svg{M256,128c0,70.7-57.3,128-128,128C57.3,256,0,198.7,0,128C0,57.3,57.3,0,128,0C198.7,0,256,57.3,256,128z};
    \fill[white] svg{M86.3,186.2H70.9V79.1h15.4v48.4V186.2z}
                 svg{M108.9,79.1h41.6c39.6,0,57,28.3,57,53.6c0,27.5-21.5,53.6-56.8,53.6h-41.8V79.1z M124.3,172.4h24.5c34.9,0,42.9-26.5,42.9-39.7c0-21.5-13.7-39.7-43.7-39.7h-23.7V172.4z}
                 svg{M88.7,56.8c0,5.5-4.5,10.1-10.1,10.1c-5.6,0-10.1-4.6-10.1-10.1c0-5.6,4.5-10.1,10.1-10.1C84.2,46.7,88.7,51.3,88.7,56.8z};
  }
}

\newcommand\orcidicon[1]{\href{https://orcid.org/#1}{\mbox{\scalerel*{
\begin{tikzpicture}[yscale=-1,transform shape]
\pic{orcidlogo};
\end{tikzpicture}
}{|}}}}

\begin{document}

\title{The Hubble tension and linear growth in Ricci holographic dark energy}

\author{Manuel Gonzalez-Espinoza$^1$ \orcidicon{0000-0003-0961-8029}}
\email{manuel.gonzalez@upla.cl}

\author{Miguel Cruz$^2$\orcidicon{0000-0003-3826-1321}}
\email{miguelcruz02@uv.mx}

\author{Joel Saavedra$^3$\orcidicon{0000-0002-1430-3008}}
\email{joel.saavedra@pucv.cl}

\affiliation{$^1$ Laboratorio de investigaci\'on de C\'omputo de F\'isica, Facultad de Ciencias Naturales y Exactas,\\ Universidad de Playa Ancha, Subida Leopoldo Carvallo 270, Valpara\'iso, Chile}

\affiliation{$^2$ Facultad de F\'{\i}sica, Universidad Veracruzana 91097, Xalapa, Veracruz, M\'exico.\\
$^3$Instituto de F\'\i sica, Pontificia Universidad Cat\'olica de Valpara\'\i so, Casilla 4950, Valpara\'\i so, Chile.}
\begin{abstract}
We test whether generalized Ricci holographic dark energy alleviates the Hubble tension. The original cutoff has the same expansion history as flat $w$CDM and reproduces its linear subhorizon growth if the matter-like holographic term clusters as dust with matched initial conditions. If this term remains smooth, growth is suppressed when normalized to the Planck $\Lambda$CDM amplitude at $z=500$, although a free present-day amplitude restores the RSD fit. CMB distance priors weaken the supernova and DESI preference for $w>-1$ to about $1\sigma$. The $Q_{DMAP}$ significance of the SH0ES-DESI tension decreases from $5.27\sigma$ in $\Lambda$CDM to $5.00\sigma$ for the original cutoff. With a free radiation-like contribution and joint primordial-abundance constraints, it falls to $3.98\sigma$, compared with $4.15\sigma$ in $\Lambda$CDM with extra radiation. The Ricci prescription thus offers little additional relief.
\end{abstract}
\maketitle
\section{Introduction}

Several components can contribute to the $a^{-3}$ term in $H^2$.
Distances constrain their sum, while the growth of structure also
depends on which components cluster. In holographic dark
energy models the choice of infrared cutoff determines which
terms appear in the expansion history. Li \cite{Li:2004rb} chose
the future event horizon. With the Hubble radius as the cutoff,
separately conserved dark energy tracks dust during matter
domination \cite{Hsu:2004ri}. The local Ricci cutoff of Gao et al.~\cite{Gao:2007ep}
yields both a matter-like term and a mode that can drive acceleration.
By allowing independent coefficients for $H^2$ and $\dot H$, Granda and
Oliveros \cite{Granda:2008dk} also obtained a term that scales as
radiation. Higher derivatives can introduce further modes beyond
the two-parameter model studied here \cite{Granda:2026lyc}.

The local distance ladder \cite{Riess:2021jrx} gives a higher $H_0$
than Planck infers from the cosmic microwave background (CMB) in
flat $\Lambda$CDM \cite{Planck:2018vyg}. Baryon acoustic oscillations
(BAO) measure distances in units of the sound horizon $r_d$ at
baryon drag \cite{DESI:2025zgx,DiValentino:2021izs,CosmoVerseNetwork:2025alb}.
For fixed $E(z)=H(z)/H_0$ at late times, BAO constrain $H_0 r_d$.
Faster expansion before drag can thus raise the inferred $H_0$ by
shortening $r_d$ \cite{Knox:2019rjx}.

Li and Wang \cite{Li:2025vqt} found a persistent Hubble tension
for the generalized Ricci model with DESI BAO and CMB distance
priors. For the original Ricci cutoff, Cardona and Sabogal
\cite{Cardona:2022pwm} obtained closer agreement with the local
value of $H_0$. Their fit included the local distance ladder and
CMB spectra, with the dark energy sound speed as a free parameter.
They found that the holographic fluid clusters like matter for a rest-frame sound speed $\hat c_s^2=0$, whereas $\hat c_s^2=1$ is excluded at $\gtrsim3\sigma$. These results motivate the two limiting prescriptions for subhorizon growth that we consider below.
From full CMB spectra, DESI BAO and supernovae, Wu et
al.~\cite{Wu:2025vfs} reported that this cutoff requires incompatible
parameters at early and late times.
Huang et al.~\cite{Huang:2026szy} found no significant alleviation of the Hubble tension with late-time data. A recent preprint by Sharma et al.~\cite{sharma2026new}, which includes curvature and a Tsallis deformation, reports the flat $w$CDM limit, the nucleosynthesis condition on the couplings and a comparison of the two clustering limits. We derive these properties for the flat, undeformed model and add CMB distance priors, a computed sound horizon and a free radiation-like density. The matter-like term has also been proposed as dark matter, which requires it to cluster \cite{Trivedi:2025sbe}.
We ask whether the Ricci cutoff can shorten $r_d$ relative to flat
$w$CDM at the same effective matter density and whether growth
measurements can distinguish these models.

We use the original Ricci cutoff as a reference because it cancels
the radiation-like contribution to $\rho_{de}$. Big bang nucleosynthesis
(BBN) constrains departures from this limit. We compare the expansion
with flat $w$CDM, allowing the radiation density to vary, and use
redshift-space distortions to test whether the matter-like holographic
term clusters.
\section{Generalized Ricci Holographic Dark Energy}
\label{sec:model}

In holographic dark energy models, the energy density associated
with an infrared cutoff of length $L$ is \cite{Li:2004rb}
\begin{equation}
 \rho_{de}=3c_{h}^2M_{Pl}^2L^{-2},
\end{equation}
where $c_{h}$ is dimensionless and
$M_{Pl}^{-2}=8\pi G$. For $L=H^{-1}$, this density is
a constant fraction of the critical density. In a spatially flat
universe with separately conserved matter and radiation, this
choice cannot drive late-time acceleration \cite{Hsu:2004ri}.

We adopt the local prescription of Granda and Oliveros
\cite{Granda:2008dk},
\begin{equation}
 \rho_{de}=3M_{Pl}^2
          \bigl(\sigma_1H^2+\sigma_2\dot H\bigr),
 \label{rhoRicci}
\end{equation}
with independent dimensionless couplings $\sigma_1$ and $\sigma_2$.
For a spatially flat FLRW metric, our curvature convention gives
\begin{equation}
 R=-6(2H^2+\dot H).
\end{equation}
The Ricci prescription \cite{Gao:2007ep} follows for
$\sigma_1=2\sigma_2$, in which case
$\rho_{de}=-\sigma_2 M_{Pl}^2 R/2$.
This contribution vanishes for a pure radiation expansion,
where $\dot H=-2H^2$.

To follow the expansion beyond this limit, we include pressureless
matter alongside radiation and keep both couplings free. Inserting
Eq.~\eqref{rhoRicci} into the Friedmann equation gives
\begin{equation}
 H^2=\frac{\rho_m+\rho_r}{3M_{Pl}^2}
       +\sigma_1H^2+\sigma_2\dot H.
 \label{eq:friedmann}
\end{equation}
We set $a_0=1$ and define $u=1+z=a^{-1}$, $E=H/H_0$ and
$\Omega_{i0}=\rho_{i0}/(3M_{Pl}^2H_0^2)$ for $i=m,r$.
Separate conservation gives $\rho_m=\rho_{m0}u^3$ and
$\rho_r=\rho_{r0}u^4$. Since $\dot u=-uH$, we have
$\dot H/H_0^2=-(u/2)\,dE^2/du$. Equation~\eqref{eq:friedmann}
then reduces to
\begin{equation}
 (1-\sigma_1)E^2+\frac{\sigma_2}{2}u\frac{dE^2}{du}
       =\Omega_{m0}u^3+\Omega_{r0}u^4.
 \label{eq:ode}
\end{equation}
For $\sigma_2>0$ and $\sigma_1\leq1$, the solution satisfying
$E(z=0)=1$ is
\begin{equation}
 E^2(z)=Cu^{-m}+B_3u^3+B_4u^4,
 \label{eq:Esol}
\end{equation}
where
\begin{equation}
 \begin{aligned}
 m&=\frac{2(1-\sigma_1)}{\sigma_2}\geq0,&
 C&=1-B_3-B_4,\\
 B_3&=\frac{2\Omega_{m0}}{\sigma_2(m+3)},&
 B_4&=\frac{2\Omega_{r0}}{\sigma_2(m+4)}.
 \end{aligned}
 \label{eq:coeffs}
\end{equation}
The homogeneous solution remains bounded as $z\to\infty$. The ratio
\begin{equation}
 1<\frac{B_3/\Omega_{m0}}{B_4/\Omega_{r0}}
   =\frac{m+4}{m+3}\leq\frac{4}{3}.
 \label{eq:Fratio}
\end{equation}
Thus $B_3=\Omega_{m0}$ and $B_4=\Omega_{r0}$ cannot hold simultaneously.

Subtracting the conserved matter and radiation densities gives
\begin{equation}
 \frac{\rho_{de}}{\rho_{crit,0}}=Cu^{-m}+A_3u^3+A_4u^4,
 \label{eq:rho_de_eff}
\end{equation}
where $\rho_{crit,0}=3M_{Pl}^2H_0^2$ and
\begin{equation}
 A_3=B_3-\Omega_{m0},\qquad A_4=B_4-\Omega_{r0}.
 \label{eq:A3A4}
\end{equation}
The homogeneous term scales as $a^m$ and has a constant equation
of state
\begin{equation}
 w_C=-1-\frac{m}{3}\leq-1.
 \label{eq:wC}
\end{equation}
For $C>0$, this term drives late-time acceleration. The equation
of state of the full holographic component generally evolves
because the $A_3$ and $A_4$ terms track matter and radiation.

\phantomsection\label{sec:bbnline}%
To isolate the effect of these terms, we compare the expansion
rate with that of a flat $\Lambda$CDM model at the same $H_0$,
$\Omega_{m0}$ and $\Omega_{r0}$. Retaining the dominant power
of $u$ in each era gives
\begin{equation}
 \begin{aligned}
 \left.\frac{H^2}{H_{\Lambda CDM}^2}\right|_{rad}
 &\simeq\frac{B_4}{\Omega_{r0}}
 =\frac{1}{1-\sigma_1+2\sigma_2},\\
 \left.\frac{H^2}{H_{\Lambda CDM}^2}\right|_{mat}
 &\simeq\frac{B_3}{\Omega_{m0}}
 =\frac{1}{1-\sigma_1+\tfrac32\sigma_2},
 \end{aligned}
 \label{eq:rescale}
\end{equation}
where we used Eq.~\eqref{eq:coeffs}. To quantify the change in
the radiation density, we express $A_4$ as an equivalent shift
in the effective number of relativistic species. Using the
normalization after $e^+e^-$ annihilation,
$\rho_r=\rho_\gamma(1+a_\nu N_{eff})$, with
$a_\nu=(7/8)(4/11)^{4/3}$ and $N_{eff}=3.046$, we obtain
\begin{equation}
 \Delta N_{eff}=\frac{1+a_\nu N_{eff}}{a_\nu}
 \left(\frac{B_4}{\Omega_{r0}}-1\right).
 \label{eq:dNeff}
\end{equation}
Primordial light-element abundances constrain the expansion rate
during big bang nucleosynthesis (BBN) with finite precision.
As a reference case, we impose the exact cancellation $A_4=0$,
or equivalently $\Delta N_{eff}=0$. This fixes
\begin{equation}
 \sigma_2=\frac{2}{m+4},\qquad
 \sigma_1=2\sigma_2=\frac{4}{m+4}.
 \label{eq:bbnline}
\end{equation}
We refer to Eq.~\eqref{eq:bbnline} as the \emph{BBN line}.
It selects the original Ricci cutoff \cite{Gao:2007ep}, for which
the radiation term retains its standard coefficient even in the
presence of matter.
The preprint \cite{sharma2026new} obtains the same relation between the couplings from nucleosynthesis. The expansion history then reduces to
\begin{equation}
 \begin{aligned}
 E^2(z)={}&(1-B_3-\Omega_{r0})u^{-m}\\
           &+B_3u^3+\Omega_{r0}u^4,
 \end{aligned}
 \label{eq:Ebbn}
\end{equation}
and the coefficient $\Omega_m^{eff}\equiv B_3$ of $u^3$ splits into
\begin{equation}
 \Omega_{m0}=B_3\frac{m+3}{m+4},\qquad A_3=\frac{B_3}{m+4}.
 \label{eq:Om0bbn}
\end{equation}
Equation~\eqref{eq:Ebbn} gives exactly the same $E(z)$ as flat
$w$CDM with matter fraction $B_3$, radiation fraction $\Omega_{r0}$
and $w=w_C$. For $m=0$ we recover the $\Lambda$CDM background,
with one quarter of the matter-like contribution supplied by the
holographic sector.
The range $0\leq m\leq2$ used below corresponds to
$-5/3\leq w\leq-1$. Reproducing $w$CDM with $w>-1$ would require $m<0$,
that is, $\sigma_1>1$. For $-3<m<0$ the homogeneous term grows with
redshift, but more slowly than matter, and leaves the early expansion
unchanged. The exclusion of $w>-1$ is thus a choice of branch that
distance data can test. Other studies of the Ricci cutoff also allow
$\sigma_2>1/2$, which corresponds to $m<0$ \cite{Zhang:2009un,Wu:2025vfs}.

The distinction between $B_3$ and $\Omega_{m0}$ matters when
comparing expansion rates. At fixed $H_0$ and $\Omega_{m0}$,
Eq.~\eqref{eq:rescale} gives a matter-era enhancement of
$(m+4)/(m+3)$ in $H^2$.
At fixed $H_0$ and $B_3$, the matched $w$CDM model has the same
$H(z)$ and hence the same distances. This equivalence extends
to the comoving sound horizon at baryon drag,
\begin{equation}
 r_d=\int_{z_d}^{\infty}\frac{c_s(z)}{H(z)}\,dz,\qquad
 c_s(z)=\frac{c}{\sqrt{3[1+R_b(z)]}},
 \label{eq:rd}
\end{equation}
provided the two models also share the same baryon loading
$R_b=3\rho_b/(4\rho_\gamma)$ and drag redshift $z_d$.
Under these conditions the
Ricci cutoff offers no additional freedom to reduce $r_d$.

\phantomsection\label{sec:offline}%
Allowing $A_4$ to vary changes the expansion rate before
recombination. We use $(m,\Delta N_{eff})$ to parametrize
this more general case. Inverting Eqs.~\eqref{eq:coeffs}
and~\eqref{eq:dNeff} gives
\begin{equation}
 \begin{aligned}
 \sigma_2&=\frac{2}{m+4}
 \left(1+\frac{a_\nu\Delta N_{eff}}{1+a_\nu N_{eff}}\right)^{-1},\\
 \sigma_1&=1-\frac{m\sigma_2}{2}.
 \end{aligned}
 \label{eq:sigma2off}
\end{equation}
The radiation coefficient is now
$B_4=\Omega_{\gamma0}[1+a_\nu(N_{eff}+\Delta N_{eff})]$.
This relation specifies the background expansion but leaves
the perturbations of the radiation-like term undetermined.
The expansion coincides with that of flat
$w$CDM$+\Delta N_{eff}$ with matter fraction $B_3$ and $w=w_C$, so the
equivalence also holds off the BBN line.
For $\Delta N_{eff}<0$, the coefficient $A_4$ is negative and
$\rho_{de}$ becomes negative at sufficiently high redshift.
In that regime the effective density admits no real infrared
cutoff $L$ in the original holographic prescription.

The solution~\eqref{eq:Esol} requires $\rho_r\propto a^{-4}$, that is, a
constant number of relativistic species. This approximation covers our distance and
growth data and introduces negligible corrections to $r_d$. During
$e^\pm$ annihilation the electron mass makes $\rho-3p$ nonzero and the Ricci
term responds to it. On the BBN line, $H^2$ then exceeds its standard value by
at most $2.4\%$, at $T\simeq0.2$~MeV. The excess is equivalent to
$\Delta N_{eff}\simeq0.04$ at neutron-to-proton freeze-out and $0.02$ at the
deuterium bottleneck, with a maximum of about $0.16$ in between, below the BBN uncertainty of $0.21$. Off this line,
$\Delta N_{eff}$ denotes the constant value reached at $z<10^8$.

\section{Background evolution}
\label{sec:background}

The deceleration parameter and the equation of state of the
total fluid follow directly from $E(z)$,
\begin{equation}
 q(z)=-1+\frac{u}{2E^2}\frac{dE^2}{du},\qquad
 w_{eff}(z)=\frac{2q(z)-1}{3}.
 \label{qz}
\end{equation}
When radiation dominates Eq.~\eqref{eq:Esol}, $q\simeq1$ and
$w_{eff}\simeq1/3$. During the subsequent matter era, the entire
$B_3u^3$ term, including its holographic contribution, scales as
dust and gives $q\simeq1/2$ and $w_{eff}\simeq0$ \cite{Hsu:2004ri,Granda:2008dk}.
For $C>0$, the term $Cu^{-m}$ eventually drives acceleration and
$w_{eff}\to w_C$. Setting $q(z_t)=0$ gives
$u_t^{m+3}(B_3+2B_4u_t)=(m+2)C$, where $u_t=1+z_t$.
For $B_3,B_4>0$ and $m\geq0$, the left-hand side increases
monotonically from zero to infinity, so the transition is unique.

Type Ia supernovae and measurements of $H(z)$ constrain $z_t$
\cite{SupernovaSearchTeam:2004lze,Farooq:2016zwm}. We evaluate $q_0$ and $z_t$
using the posterior means from Sec.~\ref{sec:results} for the
CC+SN\&SH0ES+\allowbreak DESI+\allowbreak CMB+\allowbreak BBN fit.
On the BBN line, $B_3=0.2921$ and $m=0.090$
(from $\langle w_C\rangle=-1.030$) give $q_0\simeq-0.59$ and
$z_t\simeq0.69$. For flat $\Lambda$CDM, $\Omega_{m0}=0.2958$ gives
$q_0\simeq-0.56$ and $z_t\simeq0.68$.

While $q$ depends on the full coefficient $B_3$, only the fraction
$A_3/B_3$ of the matter-like term belongs to the holographic
component. Applying energy conservation to Eq.~\eqref{eq:rho_de_eff}
gives
\begin{align}
 \frac{p_{de}}{\rho_{crit,0}}
 &=-\frac{\rho_{de}}{\rho_{crit,0}}
   +\frac{u}{3\rho_{crit,0}}\frac{d\rho_{de}}{du} \notag\\
 &=-\left(1+\frac{m}{3}\right)Cu^{-m}+\frac{A_4}{3}u^4.
 \label{eq:p_de_eff}
\end{align}
The $A_3u^3$ term cancels out of the pressure but contributes to
$\rho_{de}$ and hence to $\Omega_{de,0}=1-\Omega_{m0}-\Omega_{r0}$.
Wherever $\rho_{de}\ne0$, the equation of state is
\begin{equation}
 w_{de}(u)=\frac{-\left(1+\frac{m}{3}\right)Cu^{-m}
                 +\frac{1}{3}A_4u^4}
                {Cu^{-m}+A_3u^3+A_4u^4}.
 \label{wde}
\end{equation}
Along the background solution, the adiabatic sound speed is
\begin{equation}
 c_a^2\equiv\frac{\dot p_{de}}{\dot\rho_{de}}
 =\frac{m\left(1+\frac{m}{3}\right)Cu^{-m}+\frac{4}{3}A_4u^4}
       {-mCu^{-m}+3A_3u^3+4A_4u^4},
 \label{cs2}
\end{equation}
provided $\dot\rho_{de}\ne0$.

On the BBN line, $A_4=0$ and
$w_{de}=w_C/[1+(A_3/C)u^{m+3}]$. For $C>0$ and $A_3>0$,
$w_{de}$ decreases monotonically as the Universe expands, from
zero at high redshift to $w_C$ in the far future. For $m=0$ it
approaches $-1$ asymptotically. For $m>0$ it crosses $-1$ once, at
\begin{equation}
 1+z_\times=\left(\frac{mC}{3A_3}\right)^{1/(m+3)}.
 \label{eq:phantom_crossing}
\end{equation}
The crossing lies in the future if and only if $mC<3A_3$.
For the illustrative parameters above, the crossing occurs in the future
($z_\times\simeq-0.33$).

For CC+SN\&SH0ES+DESI+CMB+BBN, the reconstruction in
Fig.~\ref{fig:wbands} gives $w_{de}(0)\simeq-0.934$ with a 68\%
credible interval of $[-0.955,-0.917]$. The lower edge of the
95\% band also lies above $-1$ today. By monotonicity, any solution
on this branch with $w_{de}(0)>-1$ satisfies $w_{de}(z)>-1$ for
all $z\geq0$.

At the crossing, $\rho_{de}$ reaches a positive minimum while
$\dot p_{de}\ne0$. This produces a simple pole in Eq.~\eqref{cs2}
even though both $p_{de}$ and $\rho_{de}$ remain finite.
Assessing gradient stability requires a prescription for the
pressure perturbation. In particular, the zero background pressure
of the $A_3u^3$ term does not determine whether it clusters.

\section{Growth of Structures}
\label{sec:growth}

In the quasistatic limit of general relativity, the linear density
contrast $\delta$ of conserved matter on subhorizon scales obeys
\begin{equation}
 \ddot\delta+2H\dot\delta-\frac{\rho_{cl}}{2M_{Pl}^2}\delta=0,
 \label{delta_t}
\end{equation}
where $\rho_{cl}\delta$ sources the gravitational potential.
With primes denoting derivatives with respect to $N=\ln a$,
\begin{equation}
 \delta''+\left(2+\frac{H'}{H}\right)\delta'
 -\frac{3}{2}\Omega_{cl}(a)\delta=0,
 \label{growth_eq}
\end{equation}
where $\Omega_{cl}=\rho_{cl}/(3M_{Pl}^2H^2)
=\Omega_{cl,0}a^{-3}/E^2$. Radiation and the terms proportional
to $A_4$ and $C$ enter only through $H(a)$.

We compare two limits for the fraction $F=\Omega_{cl,0}/B_3$
of the matter-like density that clusters. In case (a) the
$A_3a^{-3}$ term behaves as dust with the same velocity and
density contrast as the conserved matter. Thus
$\Omega_{cl,0}=B_3=\Omega_m^{eff}$. On the BBN line, $H(a)$ and
$\Omega_{cl}(a)$ then coincide with those of flat $w$CDM with
matter fraction $B_3$ and smooth dark energy with $w=w_C$.
Identical initial conditions give identical linear growth.
Since the $A_4$ term enters only through $H(a)$, the
same holds off the BBN line with respect to $w$CDM$+\Delta N_{eff}$.
In case (b) the entire holographic component remains smooth,
so only conserved matter clusters and $\Omega_{cl,0}=\Omega_{m0}$.
In the matter era, these prescriptions approximate the subhorizon clustering and smooth limits associated with $\hat c_s^2=0$ and $\hat c_s^2=1$, respectively. For $\hat c_s^2=0$, Cardona and Sabogal \cite{Cardona:2022pwm} find equal density contrasts and velocities for matter and the holographic fluid in the matter era, as assumed in case (a). The same two limits are considered in the preprint \cite{sharma2026new}.

{
On the original Ricci line, the fraction of the matter-like
term that clusters in case (b) is
\[
\frac{\Omega_{m0}}{\Omega_m^{eff}}=\frac{m+3}{m+4}.
\]
This fraction decreases as $m$ decreases. At fixed
$\Omega_m^{eff}$, allowing $m<0$ therefore reduces the
clustered fraction in the branch with $w_C>-1$.
At $m=0$ the background matches flat $\Lambda$CDM,
while the source term in case (b) contains only three
quarters of the effective matter density.
}

When $r=B_4/(B_3a)\ll1$ and $|C|a^{m+3}/B_3\ll1$,
Eq.~\eqref{eq:Esol} gives $H'/H\simeq-3/2$ and $\Omega_{cl}\simeq F$.
Substituting $\delta\propto a^p$ into Eq.~\eqref{growth_eq} yields
\begin{equation}
 p^2+\frac{1}{2}p-\frac{3}{2}\frac{\Omega_{cl,0}}{B_3}=0,
\end{equation}
with growing root
\begin{equation}
 p_+=\frac{\sqrt{1+24\,\Omega_{cl,0}/B_3}-1}{4}.
 \label{eq:growing_exponent}
\end{equation}
We initialize the integration at $a_i=(1+z_i)^{-1}$, $z_i=500$,
using the matter-era approximation
\begin{equation}
 \delta(a_i)=1,\qquad \delta'(a_i)=p_+.
 \label{eq:growth_initial_conditions}
\end{equation}
Case (a) gives $F=1$ and $p_+=1$. In case (b) on the BBN line,
Eq.~\eqref{eq:Om0bbn} gives $F=(m+3)/(m+4)$. Even for a
$\Lambda$CDM background ($m=0$), case (b) has $F=3/4$ and
$p_+=(\sqrt{19}-1)/4\simeq0.84$.

For scale-independent growth, $\sigma_8\propto\delta$. The growth
rate and the observable probed by redshift-space distortions are
\begin{equation}
 f(z)=\frac{d\ln\delta}{d\ln a},\qquad
 f\sigma_8(z)=\sigma_8(0)\frac{\delta'(a)}{\delta(a=1)},
 \label{fs8}
\end{equation}
where $a=(1+z)^{-1}$. In case (a), $S_8=\sigma_8(0)\sqrt{B_3/0.3}$.
We either fit $\sigma_8(0)$ or match $\sigma_8(z_i)$ to the Planck
$\Lambda$CDM prediction \cite{Planck:2018vyg}. The latter choice fixes
$\sigma_8(0)=\sigma_8(z_i)\delta(a=1)/\delta(a_i)$. Inferring the
primordial amplitude $A_s$ also requires the transfer function
of each model.

For the illustrative Ricci background above, matching $\sigma_8(z_i)$
suppresses the present amplitude in case (b) to about 40\% of that
in case (a). The suppression of $f\sigma_8(0)$ is stronger because
$f(0)$ is also lower.

Since $r_i\simeq0.149$, we check the initial slope by retaining
radiation in the early expansion. Neglecting $Ca^m$ gives
$(1+r)\delta''+\delta'/2-3F\delta/2=0$, whose growing mode has
$\delta'(a_i)=p_+-p_+^2r_i/(2p_+-1/2)+O(r_i^2)$ for $\delta(a_i)=1$.
This correction lowers both present amplitudes by about $4\%$ without
significantly changing their ratio. We also test the choice of matching
epoch in Sec.~\ref{sec:results}.

\section{Data and methodology}
\label{sec:data}

Table~\ref{tab:data} summarizes the observational inputs. We use
a diagonal covariance matrix for the 30 cosmic chronometer
measurements of $H(z)$ (CC).
The sample includes $z=0.09$ \cite{Jimenez:2003iv},
$0.17$, $0.27$, $0.4$, $0.9$, $1.3$, $1.43$, $1.53$, $1.75$ \cite{Simon:2004tf} and
$0.48$, $0.88$ \cite{Stern:2009ep}. We also use the measurements at
$z=0.1791$, $0.1993$, $0.3519$, $0.5929$, $0.6797$, $0.7812$, $0.8754$, $1.037$
\cite{Moresco:2012jh}, $0.07$, $0.12$, $0.2$, $0.28$ \cite{Zhang:2012mp},
$1.363$, $1.965$ \cite{Moresco:2015cya} and
$0.3802$, $0.4004$, $0.4247$, $0.4497$, $0.4783$ \cite{Moresco:2016mzx}.

We use two alternative samples from Pantheon+
\cite{Scolnic:2021amr,Brout:2022vxf}. The SH0ES Cepheid distances to
supernova hosts \cite{Riess:2021jrx} allow us to fit the absolute
magnitude $M_B$ in the calibrated sample (SN\&SH0ES). The uncalibrated
sample (P+) measures relative distances and cannot determine
$H_0$ on its own. To test the dependence on the
supernova sample, we also replace P+ with Union3 \cite{Rubin:2023jdq} or
DES-Dovekie \cite{DES:2025sig}. We use DESI DR2 BAO \cite{DESI:2025zgx} and
the Planck distance priors on $(R,\ell_A,\omega_b)$
\cite{Chen:2018dbv}, where $R$ is the shift parameter, $\ell_A$
the acoustic scale and $\omega_b=\Omega_{b0}h^2$, with
$H_0=100h$~km\,s$^{-1}$\,Mpc$^{-1}$.
We evaluate the shift parameter with the full coefficient of $a^{-3}$, $R=\sqrt{\Omega_m^{eff}}\,H_0D_M(z_*)/c$ with $\Omega_m^{eff}=B_3$ and $D_M$ the comoving angular diameter distance. Neutrinos are massless in our calculations. They enter as radiation with $N_{eff}=3.046$, and $T_{CMB}=2.7255$~K then fixes $\Omega_{r0}h^2$. In fits with DESI we include the BBN constraints of
Ref.~\cite{Schoneberg:2024ifp}, described below.
For growth, we use the 18 Gold-2017 measurements of $f\sigma_8(z)$
\cite{Nesseris:2017vor}. The Alcock-Paczy\'nski correction
compares $H(z)D_A(z)$ with its value in each survey's fiducial
cosmology, where $D_A$ is the angular diameter distance.
We divide the predicted $f\sigma_8$ by the ratio of
the two \cite{Kazantzidis:2018rnb}.

\begin{table}[t]
\caption{Data and auxiliary constraints. $N$ is the number of entries in each input.}
\label{tab:data}
\begin{ruledtabular}
\begin{tabular}{llr}
Label & Data & $N$ \\
\hline
CC & Cosmic chronometers & 30 \\
SN\&SH0ES & Pantheon+ with SH0ES, free $M_B$ & 1657 \\
P+ & Pantheon+, uncalibrated & 1590 \\
Union3 & Binned distances, uncalibrated & 22 \\
DES-Dovekie & Uncalibrated & 1820 \\
DESI & DESI DR2 BAO & 13 \\
CMB & Priors on $(R,\ell_A,\omega_b)$ & 3 \\
BBN & Joint $(\omega_b,\Delta N_{eff})$, abundances only & 2 \\
RSD & $f\sigma_8$, Gold-2017 & 18 \\
\end{tabular}
\end{ruledtabular}
\end{table}

For BBN we use the case with free $\Delta N_{eff}$ of
Ref.~\cite{Schoneberg:2024ifp}, based only on the primordial abundances
(PDG light-element abundances and \texttt{PRyMordial} with NACRE II rates):
$\omega_b=0.02196\pm0.00063$ and $\Delta N_{eff}=-0.14\pm0.21$. We
describe it by a bivariate Gaussian. The correlation coefficient is not
published; we fix $\rho=0.50$ by requiring that the conditional
distribution at $\Delta N_{eff}=0$ reproduce the standard-radiation result
$\omega_b=0.02218\pm0.00055$ of the same reference.
On the BBN line we therefore use the Gaussian
prior $\omega_b=0.02218\pm0.00055$; for the model comparison its $\chi^2$ is
replaced by the joint likelihood at $\Delta N_{eff}=0$, which adds nearly the same contribution to $\chi^2$ for all models with
fixed radiation and thus has little effect on their comparison. With free $\Delta N_{eff}$, $\omega_b$ has a flat prior and the
joint likelihood carries all the BBN information. This replaces the
radiation constraint of Ref.~\cite{Fields:2019pfx}, which combines the
abundances with Planck data and would therefore count CMB information twice
in fits with the distance priors.
The BBN likelihood assumes a constant $\Delta N_{eff}$ throughout nucleosynthesis, which is an approximation for the Ricci model (Sec.~\ref{sec:model}). On the BBN line we neglect the transient excess in $H^2$, and off the line we use the constant value of $\Delta N_{eff}$ at $z<10^8$. A calculation of the abundances with the full expansion history would be needed to go beyond this approximation.

The CMB distance priors take the decoupling redshift $z_*$ from the
fitting formula of Ref.~\cite{Hu:1995en}, shifted by $-1.99$ so that it
returns the Planck 2018 value $z_*=1089.92$. The formula depends on $\omega_b$ and $\omega_m$ but not on $N_{eff}$.
We check this approximation by solving the recombination history and
importance sampling the chains with free $\Delta N_{eff}$. The corrected
$z_*$ shifts every parameter by at most $0.12\sigma$ and the best-fit
$\chi^2$ by less than $0.6$. The distance priors themselves cannot capture the full
response of CMB anisotropies to changes in radiation or clustering.

For fits to DESI and calibrated supernovae on the BBN line
[Eq.~\eqref{eq:Ebbn}], we sample
\begin{equation}
\boldsymbol{\theta}=\left\{H_0,\;\Omega_m^{eff},\;m,\;\omega_b,\;M_B\right\},
\label{eq:theta}
\end{equation}
where $\Omega_m^{eff}=B_3$. Only SN\&SH0ES requires $M_B$.
For each sample we compute $r_d$ by solving the recombination history
with the model's $H(z)$ and imposing $\tau_{drag}(z_d)=1$ rather than a
fitting formula for $z_d$. We derive $w_C$, the couplings
and $\Omega_{m0}$ from Eqs.~\eqref{eq:wC}, \eqref{eq:bbnline}
and \eqref{eq:Om0bbn}, respectively. Off the BBN line we also
sample $\Delta N_{eff}$ and recover the couplings from
Eq.~\eqref{eq:sigma2off}. Unless stated otherwise, Ricci denotes
case (a).

Since case (a) shares its expansion and linear growth
with flat $w$CDM, that model is our reference. We fit it with two priors
(Table~\ref{tab:priors}). Phantom $w$CDM has $-5/3\leq w\leq-1$, which
corresponds to our prior on $m$. This fit and the Ricci fit on the BBN
line are the same, and we quote one set of values for both. In the second
fit $w$ is free up to $-1/3$, which corresponds to case (a) with
$-2\leq m\leq2$, that is, without the condition $\sigma_1\leq1$.
Comparing the two tests the restriction $m\geq0$. Comparing phantom
$w$CDM with $\Lambda$CDM, its $w=-1$ limit, tests whether the data
require $m>0$. Only case (b) can be distinguished from $w$CDM, through
the growth data. With free radiation the reference is
$w$CDM$+\Delta N_{eff}$, and $\Lambda$CDM$+\Delta N_{eff}$ is a control
for the effect of extra radiation.

\begin{table*}[t]
\caption{Parameter ranges and external constraints. $\mathcal U[a,b]$ denotes a uniform prior and $\mathcal N(\mu,\sigma)$ a Gaussian with standard deviation $\sigma$.
Fits with DESI use the BBN constraints of Ref.~\cite{Schoneberg:2024ifp} described in Sec.~\ref{sec:data}: the Gaussian prior on $\omega_b$ with fixed radiation and the joint $(\omega_b,\Delta N_{eff})$ likelihood with free $\Delta N_{eff}$. We include CMB distance priors only in combination with DESI. Without DESI we fix $\omega_b=0.02218$. We adopt $T_{CMB}=2.7255$~K, a reference value $N_{eff}=3.046$ and $z_i=500$.}
\label{tab:priors}
\begin{ruledtabular}
\begin{tabular}{llll}
Parameter & Prior & Models & Data \\
\hline
$H_0$ [km\,s$^{-1}$\,Mpc$^{-1}$] & $\mathcal U[50,\,90]$ & all & all but RSD alone$^{a}$ \\
$\omega_b$ & $\mathcal N(0.02218,\,0.00055)$ & fixed radiation & with DESI \\
$\omega_b$ & $\mathcal U[0.019,\,0.026]$ + joint BBN & free $\Delta N_{eff}$ & with DESI \\
$M_B$ & $\mathcal U[-21,\,-17]$ & all & SN\&SH0ES \\
$\Omega_{m0}$ & $\mathcal U[0.1,\,0.5]$ & $\Lambda$CDM, phantom $w$CDM, $w$CDM with free $w$ & all \\
$\Omega_m^{eff}$ & $\mathcal U[0.1,\,0.5]$ & Ricci, $\Lambda$CDM$+\Delta N_{eff}$ & all \\
$m$ & $\mathcal U[0,\,2]$ & Ricci & all \\
$w$ & $\mathcal U[-5/3,\,-1]$ & phantom $w$CDM$^{b}$ & all \\
$w$ & $\mathcal U[-5/3,\,-1/3]$ & $w$CDM with free $w$ & all \\
$\Delta N_{eff}$ & $\mathcal U[-1.5,\,1.5]$ & Ricci off the BBN line, $\Lambda$CDM$+\Delta N_{eff}$, $w$CDM$+\Delta N_{eff}$ & all \\
$\sigma_8(0)$ & $\mathcal U[0.3,\,1.3]$ & $\Lambda$CDM, $w$CDM and Ricci (b) with free $\sigma_8$ & with RSD \\
\end{tabular}
\end{ruledtabular}
\begin{flushleft}\footnotesize
$^{a}$ For RSD alone we fix $H_0=68$~km\,s$^{-1}$\,Mpc$^{-1}$. The explicit factors of $H_0$ cancel in $H(z)D_A(z)$ at fixed $E(z)$.\\
$^{b}$ The map $w=-1-m/3$ carries the uniform prior on $m$ into the stated uniform prior on $w$.\\
For fixed initial amplitude we use $\sigma_8(z_i)$ from the Planck 2018 $\Lambda$CDM reference model
($H_0=67.36$~km\,s$^{-1}$\,Mpc$^{-1}$, $\Omega_{m0}=0.3153$, $\sigma_8(0)=0.8111$) and evolve it to the present with each model's growth equation.
\end{flushleft}
\end{table*}

We run Markov chain Monte Carlo simulations with
\texttt{Cobaya} \cite{Torrado:2020dgo}, using the Gelman-Rubin
criterion $R-1<0.01$ and a 30\% burn-in (50\% in the fits with free $\Delta N_{eff}$).
We use the \texttt{Cobaya} minimizer to locate the maximum a
posteriori (MAP) point. We include the BBN constraints in
the likelihood for model comparison. Since the remaining priors
are uniform within their bounds, the MAP maximizes this augmented
likelihood over the allowed parameter domain.
For fits to the same inputs we compute
\begin{equation}
 \begin{aligned}
  \Delta\mathrm{AIC}&=\Delta\chi^2_{min}+2\Delta k,\\
  \Delta\mathrm{BIC}&=\Delta\chi^2_{min}+\Delta k\ln N,
 \end{aligned}
\end{equation}
where $k$ counts sampled parameters and $N$ is the nominal number
of data entries \cite{Akaike:1974vps,Schwarz:1978tpv}. Counting the two entries of the BBN likelihood gives $N=1705$ for CC, SN\&SH0ES, DESI
and CMB, and $N=1638$ when P+ replaces
SN\&SH0ES.

For independent data sets $A$ and $B$ the loss in goodness of fit
when fitting them jointly \cite{Raveri:2018wln} is
\begin{equation}
Q_{DMAP}=\chi^2_{A+B}(\hat\theta_{AB})-\chi^2_A(\hat\theta_A)-\chi^2_B(\hat\theta_B),
\label{eq:QDMAP}
\end{equation}
where each hat denotes the corresponding MAP point. We assign the
BBN constraint to $B$ and include its contribution
once in each of $\chi^2_B$ and $\chi^2_{A+B}$ when applicable.
We approximate the null distribution of $Q_{DMAP}$ by a $\chi^2$
distribution with $\nu=N_c^A+N_c^B-N_c^{AB}$ degrees of freedom.
Here $N_c$ is the effective number of constrained parameters
estimated with \texttt{tensiometer} \cite{Raveri:2018wln,Raveri:2021wfz}.
We convert the upper-tail probability $p$ to a two-sided Gaussian
significance $\Phi^{-1}(1-p/2)$, where $\Phi$ is the standard normal
cumulative distribution function. We also quantify shifts in $H_0$
and the matter-like density, using both the Gaussian approximation
and a kernel density estimate (KDE) of the posterior for each
parameter difference \cite{Raveri:2021wfz}.

The fits with free $w$, those with Union3 and
DES-Dovekie, and the growth fits at other $z_i$ use a second
implementation of the models and of the CC, CMB and RSD likelihoods in
\texttt{Cobaya}. It takes $z_d$ from Ref.~\cite{Aizpuru:2021vhd} and the
decoupling redshift from Ref.~\cite{Hu:1995en}, and it shifts
$\ell_A$ by a constant so that the Planck best fit returns the tabulated
value. The second implementation reproduces the equivalence between phantom
$w$CDM and Ricci case (a), as well as the model comparisons and tension
estimates. Replacing the $\Lambda$CDM distance priors with those derived in
$w$CDM by Ref.~\cite{Chen:2018dbv} leaves these conclusions unchanged.

\section{Results}
\label{sec:results}

We first examine the fits on the BBN line, where the equivalence
with flat $w$CDM allows us to isolate the effect of the parameter $m$.
Table~\ref{tab:dchi2comb} compares $\Lambda$CDM and
$w$CDM with free $w$ against phantom $w$CDM, that is, against the Ricci
fit. The values $\Delta\chi^2=0$ for $\Lambda$CDM correspond to best
fits at the $m=0$ boundary. For SN\&SH0ES+DESI+BBN
(without CC), the best fit has $m=0.106$, $H_0=70.9$~km\,s$^{-1}$Mpc$^{-1}$,
$r_d=143.2$~Mpc and $\omega_b=0.02296$, the latter lying $1.4$ standard
deviations above the adopted baryon-density prior. Adding the CMB
distance priors changes these values to $m=0.072$,
$H_0=69.3$~km\,s$^{-1}$Mpc$^{-1}$ and $r_d=147.4$~Mpc.
Thus the distance priors substantially restrict the region of low
$r_d$ and high $H_0$.

\begin{figure}[t]
\centering
\includegraphics[width=\linewidth]{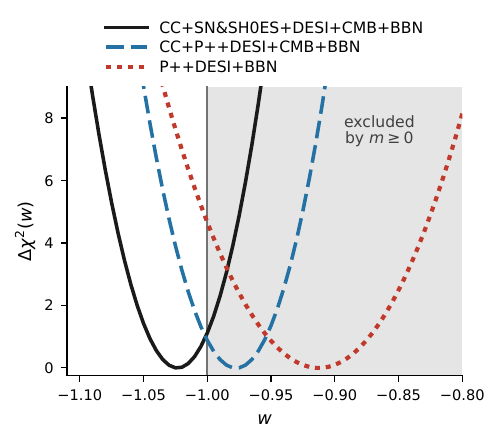}
\caption{Profile $\Delta\chi^2(w)$ of flat $w$CDM. At each value of $w$ we minimize over all other parameters, and each curve is measured from its own minimum. Ricci case (a) on the BBN line follows the same curves for $w=-1-m/3$. The condition $m\geq0$ excludes the shaded region.}
\label{fig:profile}
\end{figure}

With $w$ free, the minimum of each of these boundary
fits moves to $w>-1$. For P+ + DESI, $\chi^2$ falls by $4.67$ at
$w=-0.913$ (Fig.~\ref{fig:profile}). The posterior gives $w=-0.914^{+0.035}_{-0.040}$. Union3 and DES-Dovekie give similar results.
Both models have the same number of parameters, so these values are also
the differences in AIC and BIC with respect to Ricci. They amount to
$2.2$-$2.6\sigma$ for one parameter. Relative to $\Lambda$CDM, P+ + DESI
gives $\Delta\mathrm{AIC}=-2.67$ but $\Delta\mathrm{BIC}=+2.71$. The CMB
distance priors move the minimum to $w\simeq-0.97$ to $-0.98$ and reduce
the gain to $0.8$-$1.7$, or about $1\sigma$. When SN\&SH0ES is combined with DESI, the minimum lies slightly below $w=-1$ and a free $w$ does not improve on Ricci. Relative to $\Lambda$CDM, however, this minimum lowers $\chi^2$ by only $1.35$ without and $1.17$ with the CMB distance priors, or $1.1$-$1.2\sigma$ for one parameter. These fits therefore do not show a significant preference for $w<-1$. The data thus show a mild preference against $m\geq0$ that
depends on the supernova calibration and on the CMB priors. We do not
regard it as evidence for $w>-1$.

\begin{table}[t]
\caption{$\chi^2$ of $\Lambda$CDM and of $w$CDM with free $w$ relative to phantom $w$CDM, which coincides with Ricci on the BBN line, at their respective MAP points. The last column gives the best-fit free $w$. The combinations are those used in the tension analysis (without CC), followed by the alternative supernova samples. The baryon-density prior is included in the fits with DESI. The second $\Lambda$CDM column omits its contribution when evaluating $\chi^2$ at the same MAP points; it does not correspond to a new fit without BBN.}
\label{tab:dchi2comb}
\begin{ruledtabular}
\begin{tabular}{lcccc}
 & \multicolumn{2}{c}{$\Lambda$CDM} & \multicolumn{2}{c}{Free $w$} \\
Combination & $\Delta\chi^2$ & no BBN & $\Delta\chi^2$ & $w$ \\
\hline
DESI & $0$ & $0$ & $-1.25$ & $-0.911$ \\
SN\&SH0ES & $0$ & $0$ & $-0.33$ & $-0.912$ \\
P+ & $0$ & $0$ & $-0.45$ & $-0.894$ \\
P+ + DESI & $0$ & $0$ & $-4.67$ & $-0.913$ \\
P+ + DESI + CMB & $0$ & $0$ & $-0.89$ & $-0.977$ \\
SN\&SH0ES + DESI & $+1.35$ & $+0.49$ & $0$ & $-1.035$ \\
DESI + CMB & $+0.52$ & $+0.44$ & $0$ & $-1.028$ \\
SN\&SH0ES + DESI + CMB & $+1.17$ & $+1.04$ & $0$ & $-1.024$ \\
\hline
Union3+DESI & $0$ & $0$ & $-6.73$ & $-0.864$ \\
Union3+DESI+CMB & $0$ & $0$ & $-0.81$ & $-0.974$ \\
DES-Dovekie+DESI & $0$ & $0$ & $-5.84$ & $-0.907$ \\
DES-Dovekie+DESI+CMB & $0$ & $0$ & $-1.65$ & $-0.971$ \\
\end{tabular}
\end{ruledtabular}
\end{table}

For the full data combinations, Table~\ref{tab:chi2} separates
the contributions to $\chi^2$ at the MAP. With
CC+SN\&SH0ES+DESI+CMB+BBN, phantom $w$CDM, and hence
the Ricci model on the BBN line, lowers $\chi^2$ by
$1.13$ relative to $\Lambda$CDM. The improvement is
smaller than the AIC penalty for one extra parameter, and
$\Lambda$CDM is favored by $\Delta\mathrm{AIC}=-0.87$ and
$\Delta\mathrm{BIC}=-6.31$.
The improvement in the CMB distance fit is partly offset by a poorer
fit to DESI.
Without the CMB distance priors
(CC+SN\&SH0ES+DESI+BBN), the values for $\Lambda$CDM
are $\Delta\chi^2=+1.03$, $\Delta\mathrm{AIC}=-0.97$ and
$\Delta\mathrm{BIC}=-6.41$.
With uncalibrated Pantheon+, no improvement is found on this
line, and a free $w$ lowers $\chi^2$ by only $0.89$, with
$w=-0.978$. In all our combinations with CMB distance priors and fixed
radiation, a free $w$ raises the AIC with respect to $\Lambda$CDM by
$0.3$ to $1.5$.
These comparisons provide no statistical preference for an
additional late-time parameter within the adopted likelihood.

\begin{table*}[t]
\caption{Contributions to $\chi^2$ at the MAP and information criteria. The BBN column contains the joint $(\omega_b,\Delta N_{eff})$ likelihood of Sec.~\ref{sec:data}, evaluated at $\Delta N_{eff}=0$ for the models with fixed radiation. Here $k$ is the number of sampled parameters, and differences are relative to phantom $w$CDM, whose fit is that of Ricci on the BBN line. Ricci with free $\Delta N_{eff}$ likewise gives the fit of phantom $w$CDM$+\Delta N_{eff}$.}
\label{tab:chi2}
\begin{ruledtabular}
\begin{tabular}{lcccccccccc}
Model & CC & SN & DESI & CMB & BBN & $\chi^2_{tot}$ & $k$ & $\Delta\chi^2$ & $\Delta$AIC & $\Delta$BIC \\
\hline
\multicolumn{11}{l}{\textit{CC+SN\&SH0ES+DESI+CMB+BBN} \quad ($N=1705$)} \\
$\Lambda$CDM & 14.73 & 1482.41 & 10.57 & 6.59 & 1.13 & 1515.43 & 4 & $+1.13$ & $-0.87$ & $-6.31$ \\
Ricci, BBN line & 14.77 & 1482.20 & 11.76 & 4.56 & 1.00 & 1514.30 & 5 & - & - & - \\
$\Lambda$CDM$+\Delta N_{eff}$ & 15.45 & 1466.46 & 11.05 & 5.42 & 6.77 & 1505.14 & 5 & $-9.16$ & $-9.16$ & $-9.16$ \\
Ricci, free $\Delta N_{eff}$ & 15.42 & 1466.83 & 11.31 & 4.92 & 6.59 & 1505.07 & 6 & $-9.23$ & $-7.23$ & $-1.79$ \\
\hline
\multicolumn{11}{l}{\textit{CC+P++DESI+CMB+BBN} \quad ($N=1638$)} \\
$\Lambda$CDM & 14.74 & 1405.89 & 12.74 & 3.74 & 0.86 & 1437.96 & 3 & $+0.00$ & $-2.00$ & $-7.40$ \\
Ricci, BBN line & 14.74 & 1405.89 & 12.74 & 3.74 & 0.86 & 1437.96 & 4 & - & - & - \\
$\Lambda$CDM$+\Delta N_{eff}$ & 14.76 & 1405.89 & 12.75 & 3.73 & 0.83 & 1437.96 & 4 & $-0.00$ & $-0.00$ & $-0.00$ \\
Ricci, free $\Delta N_{eff}$ & 14.75 & 1405.89 & 12.74 & 3.74 & 0.84 & 1437.96 & 5 & $-0.00$ & $+2.00$ & $+7.40$ \\
\end{tabular}
\end{ruledtabular}
\end{table*}

\begin{figure*}[t]
\centering
\includegraphics[width=0.58\textwidth]{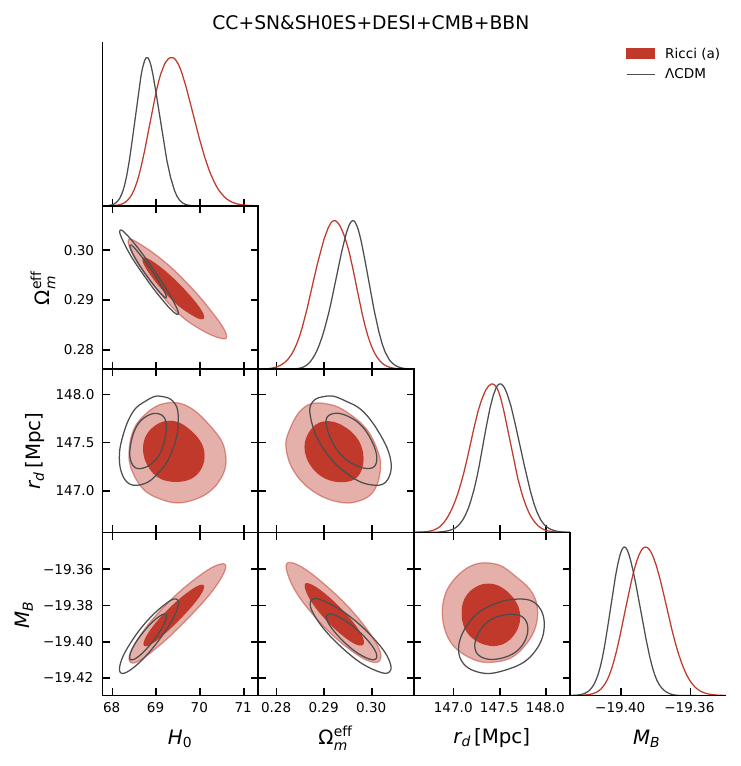}
\hfill
\includegraphics[width=0.38\textwidth]{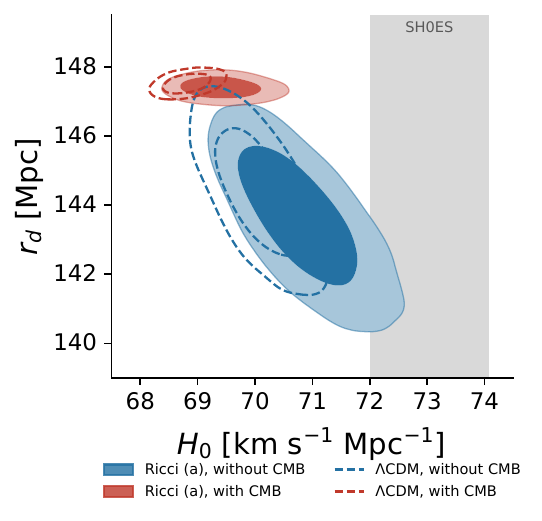}
\caption{Left: marginalized 68\% and 95\% credible regions for Ricci on the BBN line, case (a), which are also those of phantom $w$CDM, and $\Lambda$CDM, using CC+SN\&SH0ES+DESI+CMB+BBN. Right: 68\% and 95\% regions in the $H_0$-$r_d$ plane for Ricci, case (a) (filled), and $\Lambda$CDM (dashed), without (blue; CC+SN\&SH0ES+DESI+BBN) and with (red; CC+SN\&SH0ES+DESI+CMB+BBN) the CMB distance priors; the gray band indicates the SH0ES measurement. Without the distance priors Ricci gives $H_0=70.80\pm0.69$~km\,s$^{-1}$Mpc$^{-1}$ and $r_d=143.6\pm1.3$~Mpc; including them gives $r_d=147.40\pm0.21$~Mpc and the 95\% upper limit $H_0<70.3$~km\,s$^{-1}$Mpc$^{-1}$.}
\label{fig:post_bbn}
\end{figure*}

\begin{figure*}[t]
\centering
\includegraphics[width=0.85\textwidth]{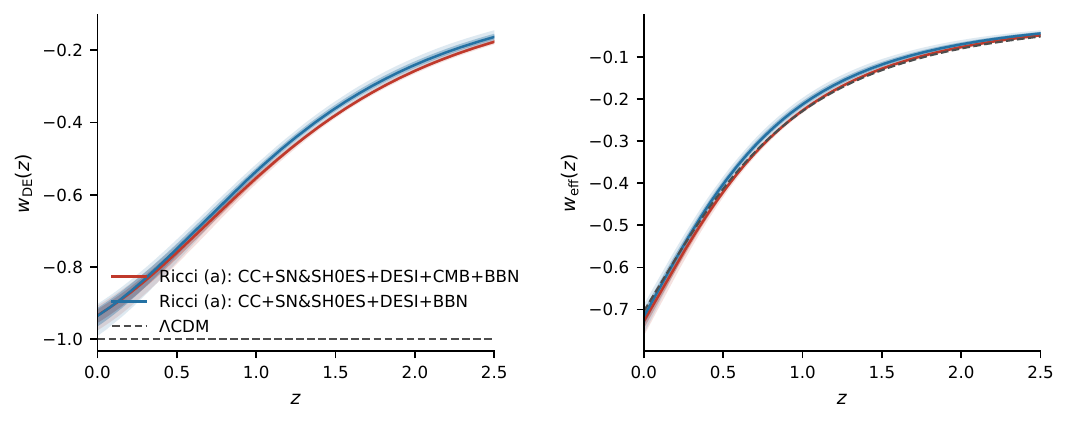}
\caption{Reconstructed equation of state $w_{de}(z)$ of the full holographic density (left) and $w_{eff}(z)$ of the total fluid (right), with 68\% and 95\% credible bands on the BBN line, for CC+SN\&SH0ES+DESI+CMB+BBN (red) and for the same data without the CMB distance priors (blue). The dashed curves show $\Lambda$CDM. The matter-like contribution $A_3$ makes $w_{de}$ tend to zero at high redshift. The bands do not establish the absence of a crossing for every posterior sample.}
\label{fig:wbands}
\end{figure*}

Table~\ref{tab:params} presents the marginalized parameter constraints.
For CC+SN\&SH0ES+DESI+CMB+BBN, the one-sided 95\% credible limit
$m<0.188$ corresponds to $w_C>-1.06$, $\sigma_1>0.955$ and
$\sigma_2>0.478$ on the BBN line. The posterior is concentrated
near the $m=0$ boundary; the resulting limit does not constitute
evidence for $w_C<-1$. With $w$ free we obtain
$w=-1.023\pm0.022$. The mean $H_0$ rises from
$68.81^{+0.26}_{-0.29}$ to $69.41^{+0.41}_{-0.51}$~km\,s$^{-1}$Mpc$^{-1}$,
whereas $r_d$ changes from $147.52\pm0.19$ to $147.40\pm0.21$~Mpc.
The shift in $H_0$ therefore does not arise from a substantial
reduction of the sound horizon. Without the local calibration,
the corresponding constraint tightens to $m<0.107$.
In that case the mean $H_0$ rises from $68.39$ to
$68.68$~km\,s$^{-1}$Mpc$^{-1}$ in Ricci but falls to $67.97\pm0.57$ when
$w$ is free, with $w=-0.979\pm0.023$. This increase in $H_0$ follows from
the restriction $w\leq-1$ and not from the data. For DESI+CMB+BBN with free $w$, the strong anticorrelation between $H_0$
and $w$ implies that matching the SH0ES value \cite{Riess:2021jrx} would
require $w\simeq-1.20$, about $4\sigma$ from the posterior mean.
The posteriors in Fig.~\ref{fig:post_bbn} illustrate the role of
the CMB distance priors in breaking the $H_0$-$r_d$ degeneracy.
Figure~\ref{fig:wbands} shows the reconstructed equations of state
of the holographic and total fluids. As discussed in Sec.~\ref{sec:background},
$w_{de}$ is not identical to $w_C$ because the holographic density
also includes the matter-like contribution.

\begin{table*}[t]
\caption{Marginalized parameter constraints (mean and 68\% credible interval; one-sided limits at 95\%). The coefficient $\Omega_m^{eff}=B_3$ multiplies $(1+z)^3$ in $E^2$; $\Omega_{m0}$ is the separately conserved matter density. The reported $\sigma_{8,0}$ and $S_8$ adopt case (a) and the reference Planck normalization at $z_i$ (Table~\ref{tab:priors}). The free-radiation constraints are conditional on the joint BBN likelihood of Sec.~\ref{sec:data}. The Ricci columns are also the constraints on phantom $w$CDM without and with free $\Delta N_{eff}$, with $w=w_C$ and matter fraction $\Omega_m^{eff}$.}
\label{tab:params}
\begin{ruledtabular}
\begin{tabular}{lccccc}
& $\Lambda$CDM & Ricci, BBN line & $w$CDM, free $w$ & $\Lambda$CDM$+\Delta N_{eff}$ & Ricci, free $\Delta N_{eff}$ \\
\hline
\multicolumn{6}{l}{\textit{CC+SN\&SH0ES+DESI+CMB+BBN}}\\
$H_0$ & $68.81^{+0.26}_{-0.29}$ & $69.41^{+0.41}_{-0.51}$ & $69.27\pm0.54$ & $70.60^{+0.60}_{-0.61}$ & $70.87^{+0.66}_{-0.65}$ \\
$\Omega_m^{eff}$ & $0.2958^{+0.0036}_{-0.0033}$ & $0.2921^{+0.0041}_{-0.0042}$ & $0.2933\pm0.0045$ & $0.2975^{+0.0035}_{-0.0036}$ & $0.2948\pm0.0042$ \\
$\Omega_{m0}$ & - & $0.2206\pm0.0027$ & - & - & $0.2116^{+0.0038}_{-0.0041}$ \\
$m$ & - & $<0.188$ & - & - & $<0.146$ \\
$w_C$ & - & $>-1.06$ & $-1.023\pm0.022$ & - & $>-1.05$ \\
$\sigma_1$ & - & $>0.955$ & - & - & $>0.966$ \\
$\sigma_2$ & - & $>0.478$ & - & - & $0.4690^{+0.0084}_{-0.0083}$ \\
$\Delta N_{eff}$ & - & - & - & $0.41^{+0.13}_{-0.12}$ & $0.37\pm0.12$ \\
$M_B$ & $-19.3973^{+0.0080}_{-0.0086}$ & $-19.385^{+0.011}_{-0.012}$ & $-19.388\pm0.013$ & $-19.342\pm0.018$ & $-19.338\pm0.019$ \\
$100\,\omega_b$ & $2.262\pm0.011$ & $2.256\pm0.012$ & $2.258\pm0.012$ & $2.261\pm0.011$ & $2.257\pm0.012$ \\
$r_d$ [Mpc] & $147.52\pm0.19$ & $147.40\pm0.21$ & $147.37\pm0.20$ & $143.5\pm1.2$ & $143.7^{+1.2}_{-1.3}$ \\
$\sigma_{8,0}$ & $0.7979^{+0.0025}_{-0.0023}$ & $0.8020^{+0.0032}_{-0.0037}$ & $0.8017\pm0.0037$ & $0.7992^{+0.0024}_{-0.0025}$ & $0.8019^{+0.0030}_{-0.0034}$ \\
$S_8$ & $0.7922^{+0.0073}_{-0.0067}$ & $0.7913^{+0.0071}_{-0.0072}$ & $0.7926\pm0.0072$ & $0.7958^{+0.0071}_{-0.0073}$ & $0.7949\pm0.0074$ \\
\hline
\multicolumn{6}{l}{\textit{CC+SN\&SH0ES+DESI+BBN}}\\
$H_0$ & $70.04\pm0.47$ & $70.80^{+0.62}_{-0.73}$ & $70.64\pm0.79$ & $71.21\pm0.70$ & $71.52\pm0.74$ \\
$\Omega_m^{eff}$ & $0.3076^{+0.0076}_{-0.0077}$ & $0.3086\pm0.0076$ & $0.3087\pm0.0076$ & $0.3044\pm0.0075$ & $0.3059\pm0.0077$ \\
$m$ & - & $<0.255$ & - & - & $<0.199$ \\
$w_C$ & - & $>-1.08$ & $-1.030\pm0.031$ & - & $>-1.07$ \\
$\Delta N_{eff}$ & - & - & - & $0.31\pm0.13$ & $0.25\pm0.14$ \\
$100\,\omega_b$ & $2.304\pm0.048$ & $2.282^{+0.051}_{-0.050}$ & $2.288\pm0.050$ & $2.305\pm0.048$ & $2.292\pm0.051$ \\
$r_d$ [Mpc] & $144.4\pm1.2$ & $143.6\pm1.3$ & $143.7\pm1.4$ & $142.1\pm1.5$ & $142.0\pm1.5$ \\
$S_8$ & $0.820\pm0.016$ & $0.831^{+0.018}_{-0.017}$ & $0.828\pm0.018$ & $0.812\pm0.016$ & $0.822\pm0.018$ \\
\hline
\multicolumn{6}{l}{\textit{CC+P++DESI+CMB+BBN}}\\
$H_0$ & $68.39^{+0.27}_{-0.28}$ & $68.68^{+0.32}_{-0.40}$ & $67.97\pm0.57$ & $68.37^{+0.79}_{-0.81}$ & $68.62^{+0.83}_{-0.84}$ \\
$\Omega_m^{eff}$ & $0.3009^{+0.0035}_{-0.0036}$ & $0.2989^{+0.0041}_{-0.0038}$ & $0.3041\pm0.0050$ & $0.3007^{+0.0035}_{-0.0037}$ & $0.2990^{+0.0040}_{-0.0039}$ \\
$m$ & - & $<0.107$ & - & - & $<0.105$ \\
$w_C$ & - & $>-1.04$ & $-0.979\pm0.023$ & - & $>-1.03$ \\
$\Delta N_{eff}$ & - & - & - & $-0.01\pm0.16$ & $-0.01\pm0.16$ \\
$r_d$ [Mpc] & $147.43\pm0.19$ & $147.37\pm0.20$ & $147.46\pm0.21$ & $147.5^{+1.6}_{-1.7}$ & $147.5\pm1.6$ \\
\end{tabular}
\end{ruledtabular}
\end{table*}

We next quantify consistency between the calibrated supernovae
and the other probes using Table~\ref{tab:tension}.
On the BBN line, $Q_{DMAP}$ decreases from $21.43$ to $20.07$
without the CMB distance priors and from $31.48$ to $30.83$ with
them. The corresponding significances decrease from $4.33\sigma$
to $3.92\sigma$ and from $5.27\sigma$ to $5.00\sigma$, respectively.
The effective number of degrees of freedom increases from $1.75$
to $2.50$ and from $1.96$ to $2.67$. The change in significance
therefore reflects both the small reduction of the goodness-of-fit
loss and the larger effective dimensionality of the comparison.
Most of the decrease arises from the change in $\nu$. These results are those of phantom $w$CDM
and are not specific to the cutoff. A free $w$ gives $4.15\sigma$ and $5.09\sigma$. It increases the loss because it improves the separate fits
but not the joint ones.
For the Gaussian parameter-shift statistic, the displacement in
$H_0$ with the CMB distance priors decreases from $4.76\sigma$ to
$3.18\sigma$; this statistic also responds to changes in the posterior
widths and cannot be identified with a comparable improvement in
the joint likelihood. For uncalibrated Pantheon+, which does not
measure $H_0$ independently, we do not report a shift in $H_0$.

\begin{table*}[t]
\caption{Top: $Q_{DMAP}$, effective degrees of freedom in parentheses, and significance from the approximate null distribution. Bottom: $H_0$ parameter-shift significance (Gaussian / KDE). BBN line denotes $\Delta N_{eff}=0$. Results with free $\Delta N_{eff}$ are conditional on the joint BBN likelihood and the compressed CMB treatment of Sec.~\ref{sec:data}. The Ricci columns are also the values for phantom $w$CDM without and with free $\Delta N_{eff}$.}
\label{tab:tension}
\footnotesize
\begin{ruledtabular}
\begin{tabular}{lccccc}
Pair & $\Lambda$CDM & $\Lambda$CDM$+\Delta N_{eff}$ & Ricci, BBN line & $w$CDM, free $w$ & Ricci, free $\Delta N_{eff}$ \\
\hline
SN\&SH0ES vs DESI+BBN & 21.43 (1.75), $4.33\sigma$ & 14.57 (1.89), $3.44\sigma$ & 20.07 (2.50), $3.92\sigma$ & 21.58 (2.32), $4.15\sigma$ & 14.57 (2.57), $3.20\sigma$ \\
SN\&SH0ES vs DESI+CMB+BBN & 31.48 (1.96), $5.27\sigma$ & 20.41 (1.94), $4.15\sigma$ & 30.83 (2.67), $5.00\sigma$ & 31.16 (2.47), $5.09\sigma$ & 20.92 (2.63), $3.98\sigma$ \\
P+ vs DESI+BBN & 2.98 (0.97), $1.75\sigma$ & - & 2.98 (1.65), $1.37\sigma$ & 0.02 (1.45), $<0.1\sigma$ & - \\
P+ vs DESI+CMB+BBN & 3.11 (0.97), $1.78\sigma$ & 3.10 (0.99), $1.77\sigma$ & 3.63 (1.68), $1.54\sigma$ & 3.17 (1.47), $1.51\sigma$ & 3.64 (1.75), $1.51\sigma$ \\
\hline
\multicolumn{6}{l}{Shift in $H_0$ (Gaussian / KDE)} \\
SN\&SH0ES vs DESI+BBN & $4.10\sigma$ / $3.87\sigma$ & $3.27\sigma$ / $3.23\sigma$ & $2.55\sigma$ / $2.38\sigma$ & $2.85\sigma$ / $2.8\sigma$ & $2.34\sigma$ / $2.26\sigma$ \\
SN\&SH0ES vs DESI+CMB+BBN & $4.76\sigma$ / $>4.79\sigma$ & $3.74\sigma$ / $3.64\sigma$ & $3.18\sigma$ / $3.01\sigma$ & $3.04\sigma$ / $3.0\sigma$ & $2.82\sigma$ / $2.80\sigma$ \\
\end{tabular}
\end{ruledtabular}
\end{table*}

The comparison of uncalibrated Pantheon+ with DESI+CMB+BBN
reveals a different effect of the additional parameter. As shown
in Table~\ref{tab:Omshift}, the goodness-of-fit loss grows from
$3.11$ to $3.63$, while the corresponding significance decreases
from $1.78\sigma$ to $1.54\sigma$ because the effective degrees
of freedom increase. In contrast, the mean difference in the
matter-like density grows from $0.032$ to $0.074$. Its marginal
shift increases from $1.71\sigma$ to $2.35\sigma$ in the Gaussian
approximation and from $1.72\sigma$ to $2.83\sigma$ with the KDE.
The result is consistent with different degeneracy directions
in the $(\Omega_m^{eff},w_C)$ plane. This tension concerns the
coefficient of the matter-like term in the expansion rather than
a measurement of the conserved matter density $\Omega_{m0}$ alone.
Both changes result from the restriction $w\leq-1$. With
$w$ free, the difference in matter density is only $-0.005$ and its
marginal shift disappears, although the P+ posterior is then about twice
as wide. The difference between P+ and DESI+BBN is also absorbed, and
$Q_{DMAP}$ falls from $2.98$ to $0.02$.
The reduction of the marginal $H_0$ shift is thus accompanied by
an increase in a different parameter shift; these statistics do
not define a quantitative transfer of tension between parameters.

\begin{table}[t]
\caption{Uncalibrated Pantheon+ versus DESI+CMB+BBN. For $\Lambda$CDM the matter density is $\Omega_{m0}$; for the Ricci model on the BBN line (phantom $w$CDM) it is $\Omega_m^{eff}$. $\Delta\Omega_m$ is the difference between the Pantheon+ and DESI+CMB+BBN means.}
\label{tab:Omshift}
\begin{ruledtabular}
\begin{tabular}{lccc}
& $\Lambda$CDM & Ricci, BBN line & $w$CDM, free $w$ \\
\hline
$Q_{DMAP}$ (dof) & 3.11 (0.97) & 3.63 (1.68) & 3.17 (1.47) \\
Significance & $1.78\sigma$ & $1.54\sigma$ & $1.51\sigma$ \\
$\Delta\Omega_m$ & 0.032 & 0.074 & $-0.005$ \\
Shift, Gaussian & $1.71\sigma$ & $2.35\sigma$ & $0.1\sigma$ \\
Shift, KDE & $1.72\sigma$ & $2.83\sigma$ & $0.1\sigma$ \\
\end{tabular}
\end{ruledtabular}
\end{table}

\begin{figure}[t]
\centering
\includegraphics[width=\linewidth]{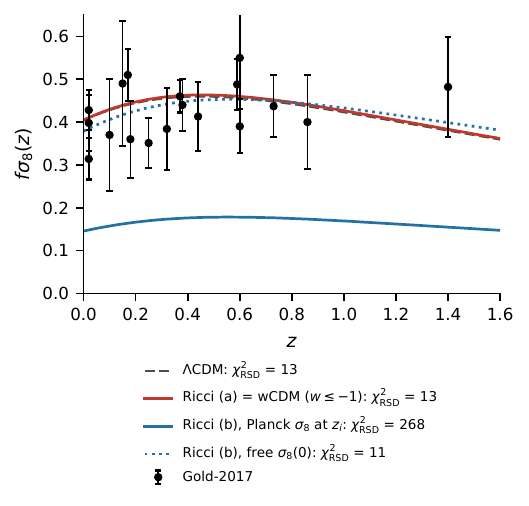}
\caption{$f\sigma_8(z)$ at the best fit of CC+SN\&SH0ES+DESI+CMB+BBN+RSD compared with the Gold-2017 compilation. Case (a) is also the prediction of phantom $w$CDM and is close to $\Lambda$CDM. Case (b) with the initial amplitude matched to the Planck $\Lambda$CDM reference at $z_i=500$ gives $\sigma_8(0)\simeq0.34$; allowing a free normalization yields $\sigma_8(0)\simeq0.89$.}
\label{fig:fs8}
\end{figure}

The growth data provide an additional test of the degeneracy
at the background level. Figure~\ref{fig:fs8} compares predictions
for $f\sigma_8(z)$ with the 18 Gold-2017 points. Under the
prescriptions in Sec.~\ref{sec:growth}, case (a) is equivalent
to the matched $w$CDM model and gives $\chi^2_{RSD}\simeq13$-$14$,
comparable to $\Lambda$CDM. Case (b) differs from that
model only in the clustering of the $A_3$ term. For case (b), fixing $\sigma_8(z_i)$
at $z_i=500$ to the Planck $\Lambda$CDM reference value gives
$\sigma_8(0)\simeq0.33$-$0.39$ and a deterioration of the fit
by $\Delta\chi^2=+246$ to $+281$ relative to $\Lambda$CDM,
depending on the background data combination.
Relative to phantom $w$CDM with the same normalization,
CC+SN\&SH0ES+\allowbreak DESI+\allowbreak CMB+\allowbreak BBN+\allowbreak
RSD gives $\Delta\chi^2=+271.5$. Changing the matching epoch to $z_i=300$ or $1000$ does not change this
conclusion. In these fits the
growth data push $m$ to $0.33$-$0.34$, where the clustering fraction $F$
is larger but the other data are fitted worse.
When $\sigma_8(0)$ is instead fitted, case (b) gives
$\Delta\chi^2=-2.4$ to $-2.9$ and
$\Delta\mathrm{AIC}=+1.1$ to $+1.6$ relative to the fixed-amplitude
$\Lambda$CDM baseline, while freeing $\sigma_8(0)$ in $\Lambda$CDM
itself gives $\Delta\chi^2=-0.8$ to $-1.5$.
Compared with phantom $w$CDM with the same freedom in
$\sigma_8(0)$, case (b) gives only $\Delta\chi^2=-0.8$ for the same number
of parameters. These data therefore cannot separate the two when the
amplitude is free.
Case (b) requires $\sigma_8(0)\simeq0.89$, about $2.3$-$2.7$
times the amplitude obtained with the reference normalization.
To test whether this conclusion survives lifting $m\geq0$, we
reweight the free-$w$ background chains on the BBN line (CC, DESI DR2,
CMB distance priors, Gaussian BBN baryon-density prior and either
SN\&SH0ES or uncalibrated Pantheon+) with the Gold-2017 likelihood.
After removing the first 30\% of each of the eight chains per combination,
we retain 22590 and 13787 samples, respectively, with their original weights.
We integrate Eq.~\eqref{growth_eq} for both clustering prescriptions and
marginalize over a common uniform prior $0.3\leq\sigma_8(0)\leq1.3$.
The 68\% credible intervals for case (a) give $\sigma_8(0)=0.769\pm0.029$
for both combinations. For case (b) they give $0.892\pm0.034$ and
$0.897\pm0.034$, respectively, with $m=0.070\pm0.067$ and
$m=-0.061^{+0.068}_{-0.070}$. The relative importance-weight overlap exceeds 98\%. Profiling over the amplitude, the differences between the
lowest $\chi^2$ values on the sampled backgrounds are $-0.86$ and $-1.16$
for (b) relative to (a). Thus the nonphantom branch does not remove the
need for a larger present-day amplitude, nor do these data significantly
prefer either clustering prescription with a free amplitude.
For RSD alone with the fixed initial amplitude, case (b) favors
the upper prior boundary $m=2$, at which the clustering fraction
$F=(m+3)/(m+4)$ is largest. Its minimum also lies at the upper prior boundary $\Omega_m^{eff}=0.5$ and still gives $\Delta\chi^2=+51.8$ relative to $\Lambda$CDM.
The poor fit of case (b) is therefore conditional on the imposed
initial normalization. Establishing whether the fitted amplitude can arise from an acceptable primordial $A_s$ requires the transfer functions and CMB anisotropies of the model, which Cardona and Sabogal \cite{Cardona:2022pwm} computed for a constant $\hat c_s^2$. Their exclusion of $\hat c_s^2=1$ agrees with the poor fit of case (b) when we impose the Planck normalization. The preprint \cite{sharma2026new} also finds that the smooth limit requires a larger $\sigma_8(0)$. Our two limiting prescriptions do not by themselves constrain a continuous clustering fraction.

\begin{figure}[t]
\centering
\includegraphics[width=\linewidth]{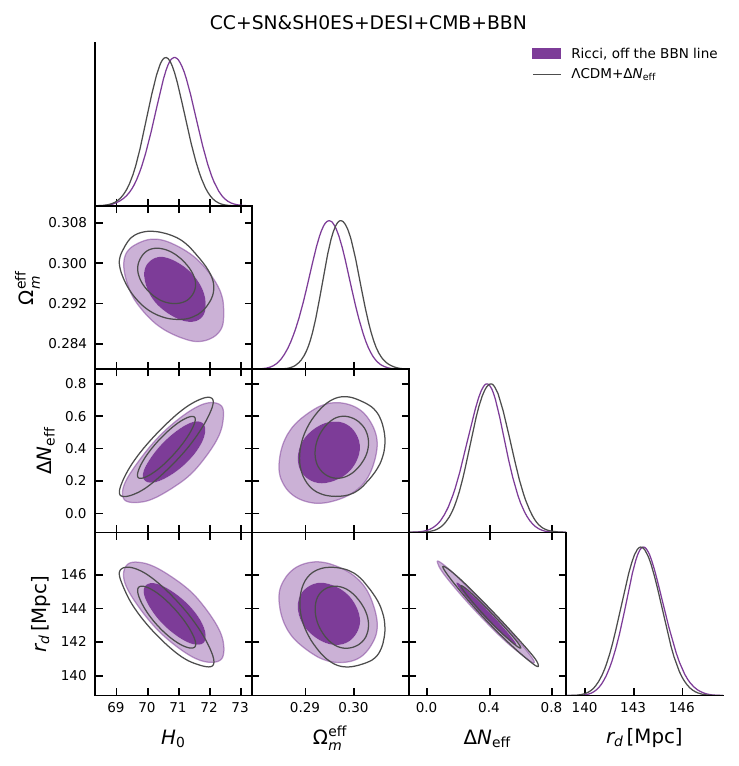}
\caption{Marginalized 68\% and 95\% credible regions for Ricci with free $\Delta N_{eff}$ and $\Lambda$CDM$+\Delta N_{eff}$, using CC+SN\&SH0ES+DESI+CMB+BBN. Their common $H_0$-$r_d$ degeneracy reflects the additional freedom in the radiation density. The constraints use the joint BBN likelihood and the CMB distance priors of Sec.~\ref{sec:data}.}
\label{fig:post_off}
\end{figure}

Finally, we allow the radiation-like density to vary.
Figure~\ref{fig:post_off} compares the Ricci model with free
$\Delta N_{eff}$, equivalent to phantom
$w$CDM$+\Delta N_{eff}$, against $\Lambda$CDM$+\Delta N_{eff}$ for
CC+SN\&SH0ES+\allowbreak DESI+\allowbreak CMB+\allowbreak BBN. Their similar posteriors show that
the reduction of $r_d$ and the corresponding increase in $H_0$
are largely reproduced by varying the radiation density in
$\Lambda$CDM. With the CMB distance priors, the $Q_{DMAP}$ values
are $20.41$ and $20.92$ for $\Lambda$CDM$+\Delta N_{eff}$ and
Ricci with free radiation, respectively; the residual significances
are $4.15\sigma$ and $3.98\sigma$. Since $Q_{DMAP}$ is
not lower for Ricci, this difference comes entirely from $\nu$. For the full calibrated data
combination, Ricci improves upon $\Lambda$CDM$+\Delta N_{eff}$
by only $\Delta\chi^2=-0.07$, yielding $\Delta\mathrm{AIC}=+1.93$
and $\Delta\mathrm{BIC}=+7.37$ for the extra parameter $m$.
A free $w$ leaves this minimum unchanged, at $w=-1.006$. With uncalibrated Pantheon+ it lowers $\chi^2$ by only $0.62$, at $w=-0.989$ and $\Delta N_{eff}\simeq0$. $\Lambda$CDM$+\Delta N_{eff}$ has the lowest AIC of
the calibrated fits, but at the cost of the radiation penalty discussed
next.

With the SH0ES calibration, the inferred radiation shifts are
$\Delta N_{eff}=0.41^{+0.13}_{-0.12}$ and $0.37\pm0.12$ for
$\Lambda$CDM$+\Delta N_{eff}$ and Ricci, respectively.
The joint BBN likelihood contributes $\chi^2_{BBN}=6.77$
and $6.59$ at the respective MAP points, compared with $1.13$ and
$1.00$ for the models with fixed radiation. Since this likelihood uses
primordial abundances alone, the increase of about $5.6$ indicates a moderate tension between the radiation density preferred by the calibrated supernovae and that inferred from BBN. For the two entries of this likelihood, $\chi^2_{BBN}=6.6$-$6.8$ corresponds to about $2.1\sigma$.
The uncalibrated combination gives $\Delta N_{eff}=-0.01\pm0.16$
for Ricci and no fit improvement
($\Delta\chi^2\simeq0$ relative to $\Lambda$CDM), with the best fit
at $m=0$. As noted in Sec.~\ref{sec:model}, negative
$\Delta N_{eff}$ also implies a negative holographic density at
sufficiently high redshift. The results off the BBN line are
therefore conditional on the compressed CMB treatment, the approximation of constant $\Delta N_{eff}$ in the BBN likelihood and the background interpretation of this sector.

\section{Final remarks}
\label{sec:discussion}
\label{sec:conclusions}

The effect of the Ricci cutoff on the sound horizon depends on which
matter density is held fixed. Distances probe the coefficient
$B_3=\Omega_{m0}+A_3$, whereas the enhancement of $H^2$ in
Eq.~\eqref{eq:rescale} refers to fixed $H_0$ and $\Omega_{m0}$.
On the BBN line the expansion is identical to that of flat $w$CDM
with $w=-1-m/3$ and matter fraction $B_3$. At fixed baryon loading
and drag redshift, both models predict the same $r_d$. Increasing
$m$ suppresses the term $C(1+z)^{-m}$ at positive redshift, allowing
a higher $H_0$ at fixed distance without substantially reducing
$r_d$ (Table~\ref{tab:params}). Phantom $w$CDM gives the same response
without a holographic cutoff.

The calibrated joint fit constrains $m<0.188$ at 95\% credibility on the BBN line
and provide no statistical preference for Ricci over $\Lambda$CDM.
For SN\&SH0ES versus DESI+CMB+BBN, the tension decreases from
$5.27\sigma$ to $5.00\sigma$ mainly because the effective number of
degrees of freedom increases, rather than because of an appreciably
better joint fit. For uncalibrated Pantheon+ the marginal shift in
the matter-like density increases despite a lower joint-fit tension
significance. This shift disappears when $w$ is free. As the two
comparisons use different supernova samples, the changes cannot be
interpreted as a quantitative transfer of tension. Uncalibrated
supernovae and DESI prefer $w>-1$, but this preference is not
significant when the CMB distance priors are included. A detection of
constant $w>-1$ would exclude the branch $\sigma_1\leq1$, not the Ricci
cutoff itself.

The distinction between $B_3$ and $\Omega_{m0}$ also determines the
growth of structure. On the BBN line the holographic contribution
$A_3/B_3=1/(m+4)$ accounts for approximately a quarter of the
matter-like density. If it clusters as dust, the equivalence to
$w$CDM extends to linear subhorizon growth for matched initial
conditions, and the inferred $S_8$ remains close to that of
$\Lambda$CDM. If it remains smooth, even a $\Lambda$CDM background
has a clustered fraction of only $F=3/4$ and a matter-era growth
exponent $p_+\simeq0.84$. With the Planck reference amplitude at
$z_i=500$, this prescription underpredicts the RSD measurements.
Fitting $\sigma_8(0)\simeq0.89$ restores agreement
(Fig.~\ref{fig:fs8}), including when $w>-1$ is allowed. These data
alone do not determine the clustering fraction or establish whether
the fitted amplitude is consistent with the primordial spectrum.

This distinction helps interpret the discrepancy with full CMB
analyses. Wu et al.~\cite{Wu:2025vfs} find $w>-1$ with late-time data,
but their joint fit including ACT spectra has $m\simeq1.5$ and
$\sigma_8\simeq0.41$. Using their parameters and our initial
normalization, the growth equation gives $\sigma_8(0)\simeq0.44$
in the smooth limit and $0.87$ in the clustered limit. This agreement
with the smooth limit does not establish which prescription they
used. Cardona and Sabogal~\cite{Cardona:2022pwm} exclude
$\hat c_s^2=1$, favoring a clustering fluid, yet their fit with free
sound speed also prefers $m\simeq2.2$, well above our bound. A
comparison using the same data and a Boltzmann treatment of the
perturbations is needed to resolve these differences.

Away from the BBN line, a positive $A_4$ accelerates the early
expansion and shortens the sound horizon. With the adopted CMB
distance priors and abundance-only BBN likelihood, the residual
Hubble tension is $3.98\sigma$, compared with $4.15\sigma$ for
$\Lambda$CDM with extra radiation. The improvement in tension is
largely reproduced by varying the radiation density in $\Lambda$CDM,
and the required shift $\Delta N_{eff}\simeq0.4$ is in moderate tension
with the primordial abundances. Moreover, the mapping to
$\Delta N_{eff}$ specifies the background but not the perturbations
of the radiation-like term. Our use of compressed CMB information
and a constant $\Delta N_{eff}$ in the BBN likelihood limits the
interpretation of these fits. A full CMB analysis should include
this sector's perturbations and the sensitivity of the damping tail
to $N_{eff}$~\cite{Hou:2011ec}.

Thus the Ricci prescription offers no additional mechanism for
resolving the Hubble tension at the background level. Its distinctive
physical question is whether the holographic matter-like component
participates in structure formation.

\section*{Acknowledgments}
M.~Cruz's work was partially supported by S.N.I.I. (SECIHTI-M\'exico). J.S. acknowledges the hospitality of the Facultad de F\'isica at the Universidad Veracruzana, where this work was initiated.

\section*{Use of AI-assisted tools}
ChatGPT-6.2 Astra (OpenAI) assisted with independent numerical checks, literature organization, and figures preparation. The authors retain responsibility for the scientific content and submission decision.

\section*{Data availability}
This work uses publicly available observational compilations and published likelihood constraints, identified and cited in Sec.~\ref{sec:data}. No new observational data were collected. The numerical results obtained from these inputs are presented in the tables and figures of this article.

\end{document}